\documentclass[conference]{IEEEtran}
\IEEEoverridecommandlockouts
\usepackage{cite}
\usepackage{amsmath,amssymb,amsfonts}
\usepackage{algorithmic}
\usepackage{graphicx}
\usepackage{textcomp}
\usepackage{float}
\def\BibTeX{{\rm B\kern-.05em{\sc i\kern-.025em b}\kern-.08em
    T\kern-.1667em\lower.7ex\hbox{E}\kern-.125emX}}

\usepackage{comment}

\usepackage{listings}
\usepackage{xcolor}

\lstdefinestyle{customc}{
    language=C,
    basicstyle=\ttfamily\small,
    keywordstyle=\color{blue},
    commentstyle=\color{green!50!black},
    stringstyle=\color{red},
    showstringspaces=false,
    breaklines=true,
    frame=single
}

\usepackage{caption}
\makeatletter
\let\originalIEEEtitlepagestyle\ps@IEEEtitlepagestyle
\def\ps@IEEEtitlepagestyle{%
  \originalIEEEtitlepagestyle
  \def\@oddhead{\hfil
    \footnotesize 2026 21st International Conference on Emerging Technologies (ICET)
    \hfil}%
  \def\@evenhead{\@oddhead}%
}
\makeatother

\begin{document}

\title{Urdu-C: A Localized Educational C-Like Compiler with Multi-Backend Code Generation and Program Visualization
}

\author{\IEEEauthorblockN{Syed Sarib Sultan}
\IEEEauthorblockA{\textit{School of Electrical Engineering and Computer Science} \\
\textit{National University of Sciences and Technology}\\
Islamabad, Pakistan \\
ssultan.bscs22seecs@seecs.nust.edu.pk}
\and
\IEEEauthorblockN{Adnan Rashid}
\IEEEauthorblockA{\textit{School of Electrical Engineering and Computer Science} \\
\textit{National University of Sciences and Technology}\\
Islamabad, Pakistan \\
adnan.rashid@seecs.nust.edu.pk}
}

\IEEEpubid{\makebox[\columnwidth]{%
979-8-3195-3740-9/26/\$31.00~\copyright~2026 IEEE\hfill}%
\hspace{\columnsep}\makebox[\columnwidth]{}}

\maketitle


\begin{abstract}
Programming languages predominantly use English-based syntax and terminology, which may introduce an additional learning barrier for novice programmers whose primary language is not English. This paper presents \textit{Urdu-C}, a localized educational C-like compiler and visualization environment designed for Urdu-speaking beginner programmers. Urdu-C allows learners to write programs using Roman Urdu keywords while retaining programming constructs and semantics familiar from C. The system implements a modular compilation pipeline comprising lexical analysis, recursive-descent parsing, semantic analysis, and Three-Address Code (TAC) generation. Its multi-backend architecture supports a Minimal Tape Machine (MTM) backend and LLVM Intermediate Representation (LLVM IR), enabling supported programs to be compiled into native executables using Clang. To support learning, a browser-based visualization interface exposes source code, lexical tokens, abstract syntax trees, semantic-analysis results, TAC, and backend outputs within a unified environment. The compiler also provides scope- and type-aware semantic checking and typo-sensitive diagnostic suggestions. The implementation is validated using representative programs involving control flow and recursion, together with an automated suite of 13 unit and integration tests. Urdu-C demonstrates how language localization, compiler-pipeline visualization, and multi-backend compilation can be integrated into a lightweight educational programming environment.
\end{abstract}

\begin{IEEEkeywords}
Urdu-C, Compiler Design, Program Visualization, Educational Programming Languages, Localized Programming, Compiler Education
\end{IEEEkeywords}


\section{Introduction} \label{SEC:Intro}

Programming is a fundamental skill across computer science, engineering, data science, and related disciplines. However, learning to program remains challenging for many novice learners, particularly during their first exposure to variables, control structures, functions, program execution, and debugging~\cite{bennedsen2007failure, fincher2004computer}. Beginners may also struggle to interpret compiler diagnostics and relate source-code statements to their effects during execution~\cite{spohrer1986novice, lahtinen2005study, mccartney2007successful}.

These difficulties may be amplified in multilingual educational environments. Most mainstream programming languages use English-based keywords and technical terminology, requiring non-native English speakers
to encounter programming concepts and specialized vocabulary simultaneously. For some beginners, this linguistic demand may add to the cognitive effort already required to understand unfamiliar computational concepts~\cite{sweller1988cognitive, prasad2022programming}. Keyword localization alone does not remove all language-related difficulties:
operators, punctuation, identifiers, diagnostics, and instructional material also affect accessibility. Urdu-C therefore treats localized keywords as one element of a broader educational environment, rather than as a complete solution to the linguistic barrier.

Existing support for novice programmers can be grouped into three relevant directions. Educational languages such as Karel, Quorum, and Hedy simplify
or progressively introduce programming constructs~\cite{pattis1994karel,
stefik2013empirical, hermans2020hedy}, while program-visualization systems expose program state, control flow, and execution behavior~\cite{myers1990taxonomies, ben2001program,
diehl2007software}. Localization efforts additionally adapt instructional content or software interfaces to users' linguistic contexts. These capabilities are generally provided separately. Comparatively less
attention has been given to educational compiler environments that incorporate localized constructs into a compilable C-like source language while also exposing successive compilation stages and supporting multiple code-generation backends.

To address this gap, this paper presents \textit{Urdu-C}, a localized educational C-like compiler and visualization environment for Urdu-speaking beginner programmers. Urdu-C uses Roman Urdu keywords such as \textit{agar}, \textit{warna}, \textit{jab\_tak}, \textit{kaam}, \textit{chaapo}, and
\textit{wapas}, while retaining conventional operators, delimiters, expressions, and C-like program structure. The objective is not to eliminate every linguistic difficulty or replace conventional C. Instead, Urdu-C provides a bounded transitional environment in which familiar terms are attached to introductory programming constructs while the notation
needed for subsequent transition to C is preserved. This localized vocabulary is combined with semantic diagnostics and visualization of how source programs are analyzed, represented, and translated.

Urdu-C implements lexical analysis, recursive-descent parsing, semantic analysis, and Three-Address Code (TAC) generation, together with Minimal Tape Machine (MTM) and LLVM IR backends. Its browser-based visualizer exposes source code, tokens, Abstract Syntax Trees (ASTs), semantic-analysis results, TAC, and backend outputs within a unified interface. Scope- and type-aware semantic checking and typo-sensitive identifier suggestions further provide beginner-oriented diagnostic support.

The primary contributions of this paper are as follows:

\begin{itemize}
    \item A bounded source-language localization approach that maps Roman Urdu terms to introductory procedural constructs while deliberately retaining C-like expression and control-flow notation to support subsequent transition to conventional C.

    \item A modular multi-backend compiler comprising lexical analysis, recursive-descent parsing, semantic checking, TAC generation, an MTM backend, and LLVM IR generation for native compilation.
    
    \item An interactive compiler-pipeline visualizer that exposes tokens, ASTs, semantic-analysis results, TAC, and backend outputs, making the compilation process more transparent to learners.
    
    \item Beginner-oriented semantic diagnostics combining scope and type checking with edit-distance-based suggestions for potentially mistyped identifiers.
    
    \item Technical validation using representative control-flow and recursive programs and an automated suite of 13 unit and integration tests covering the major compiler stages and backends.
\end{itemize}

The present work focuses on the design, implementation, visualization, and technical validation of Urdu-C; controlled evaluation of its educational effectiveness with Urdu-speaking learners is left for future work.

The remainder of this paper is organized as follows. Section~\ref{SEC:Back_N_Related_Work} reviews related work. Section~\ref{SEC:urduc_lang_system} presents the Urdu-C language and system design. Section~\ref{SEC:Comp_and_visual_frame} describes the compiler and visualization framework. Section~\ref{SEC:implem_n_disc_n_future_direc} presents the implementation and technical evaluation, and Section~\ref{SEC:Conclusion} concludes the paper.


\section{Background and Related Work}
\label{SEC:Back_N_Related_Work}

Programming-education research has produced several languages and learning environments intended to support novice programmers. The work most relevant to Urdu-C falls into three categories: educational programming languages, program-visualization and debugging environments, and localized or multilingual computing approaches. Examining these categories together is necessary because Urdu-C combines elements that have generally been investigated separately.

Educational programming languages seek to make introductory programming more accessible through simplified or learner-oriented language design. Karel provides a reduced environment for introducing fundamental programming and problem-solving concepts~\cite{pattis1994karel}, while Quorum adopts an evidence-based approach in which language-design decisions are informed by empirical studies~\cite{stefik2013empirical}. Hedy follows a gradual model that progressively introduces programming constructs and syntactic complexity across multiple levels~\cite{hermans2020hedy,gilsing2022design}. Collectively, these systems demonstrate how language design can support novice programmers.

Program visualization complements these approaches by exposing otherwise hidden aspects of program behavior. Early work established taxonomies and pedagogical foundations for visual programming and program visualization~\cite{myers1990taxonomies,ben2001program,diehl2007software}, while more recent studies continue to investigate visualization-based approaches for improving engagement and understanding of programming concepts~\cite{kesler2022active}. Such support is particularly relevant because novice programmers often struggle to relate source-code statements to program behavior and to interpret and correct programming errors~\cite{spohrer1986novice,lahtinen2005study,mccartney2007successful}. These observations also motivate the explicit semantic feedback and typo-sensitive identifier suggestions incorporated into Urdu-C.

Language accessibility introduces another consideration in multilingual educational settings. Software-localization research has emphasized adapting computing systems to users' linguistic and cultural contexts~\cite{abufardeh2010impact}, while home-language support has also been investigated in programming education as a means of reducing linguistic barriers~\cite{prasad2022programming}. However, localization efforts commonly focus on instructional content or user-interface translation rather than incorporating localized constructs directly into a compiler and exposing their transformation through successive compilation stages.

The existing approaches provide three largely separate forms of educational support. Languages such as Karel, Quorum, and Hedy simplify the programming environment, apply evidence-informed language-design decisions, or progressively introduce syntactic complexity. Program-visualization environments primarily expose runtime behavior, program state, and control
flow, whereas localization efforts commonly focus on instructional content or user-interface translation. Urdu-C occupies the intersection of these directions. It retains a C-like procedural model, incorporates a bounded Roman Urdu vocabulary directly into the compilable source language, and exposes the transformation of source programs through successive compiler
stages. Its distinguishing contribution is therefore not keyword substitution alone, but the integration of localized source constructs,
scope- and type-aware diagnostics, compiler-pipeline visualization, and TAC, MTM, and LLVM outputs within a single lightweight prototype.


\section{Urdu-C Language and System Design}
\label{SEC:urduc_lang_system}

Urdu-C is a localized educational programming environment that retains the procedural model and familiar constructs of C while introducing Roman Urdu keywords for common programming operations. Rather than defining a new programming paradigm, it provides a localized interface to variables, expressions, conditionals, loops, functions, and input/output operations. The objective is to improve linguistic accessibility while preserving concepts that learners will subsequently encounter in conventional programming languages.

Three considerations guided the design. First, \textit{accessibility} is supported through Roman Urdu keywords that can be entered using a conventional keyboard. Second, \textit{educational transparency} is provided by exposing intermediate compiler artifacts rather than treating compilation as a black-box process. Third, \textit{compatibility and extensibility} are maintained through a C-like language structure and modular compiler organization, facilitating both learner transition and future extensions.

\begin{figure}[H]
\centering
\includegraphics[width=0.93\linewidth]{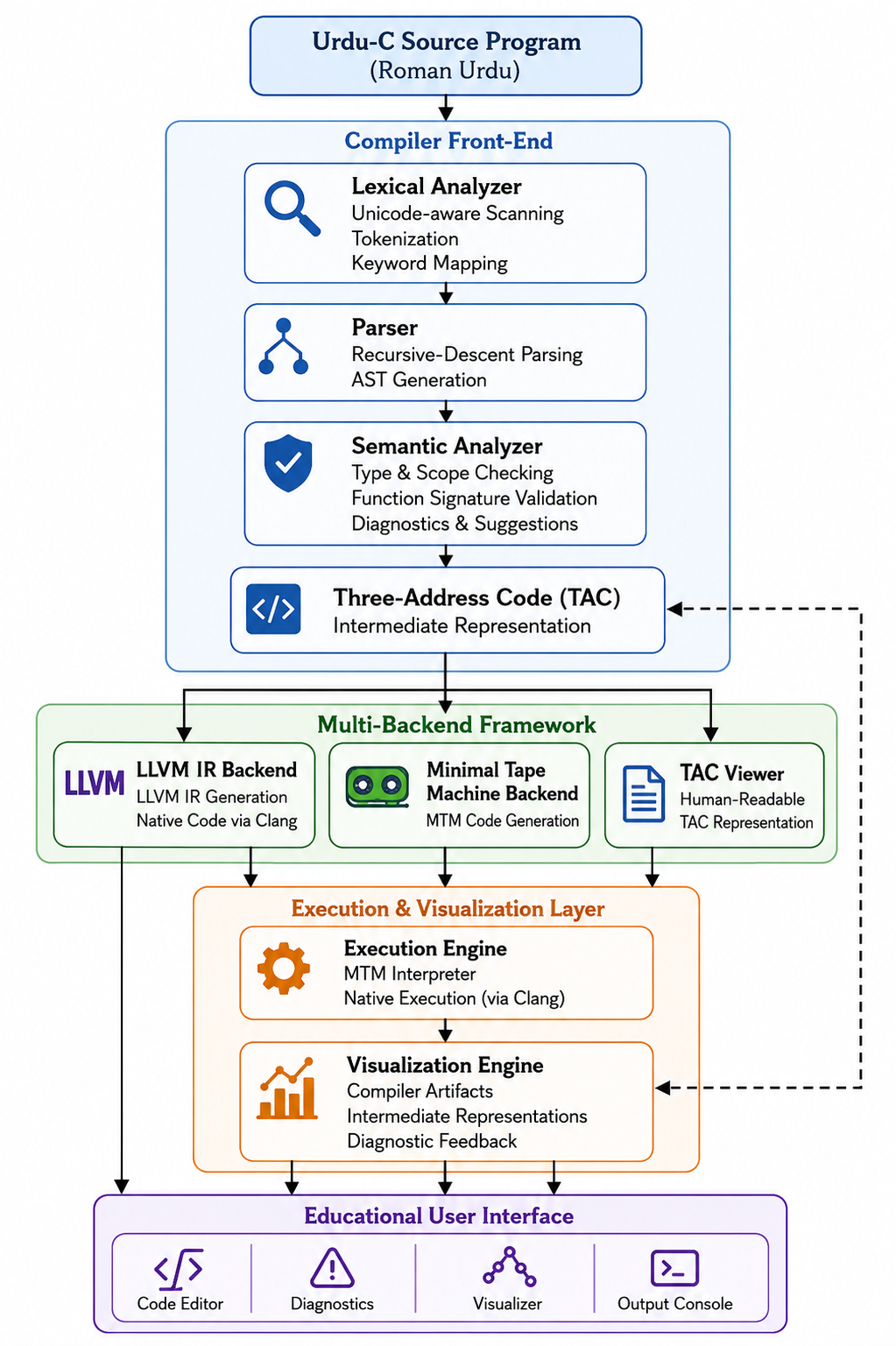}
\caption{Overall Architecture of the Urdu-C Compiler and Visualization Framework}
\label{fig:urduc_arch}
\end{figure}

Figure~\ref{fig:urduc_arch} presents the overall architecture. Urdu-C source programs pass through lexical, syntax, and semantic analysis before intermediate and target-specific representations are generated. TAC provides an explicit intermediate representation, while the available output paths include TAC, a MTM backend, and LLVM Intermediate Representation (LLVM IR). LLVM output can subsequently be processed by Clang to produce native executables, whereas MTM provides a compact educational target. Compiler artifacts from these stages are also exposed through the visualization interface described in Section~\ref{SEC:Comp_and_visual_frame}.

The current source language implements a compact but non-trivial subset of C suitable for introductory programming and compiler education. It supports
integer and floating-point variables, arithmetic and logical expressions, conditional statements, loops, functions, recursion, return statements, and basic output operations. The localized vocabulary was selected to cover these implemented introductory constructs while maintaining direct correspondence with their C-like counterparts. Table~\ref{tab:keywords} summarizes the selected Roman Urdu keywords and their corresponding constructs.

\begin{table}[!ht]
\caption{Selected Urdu-C Keyword Mappings}
\label{tab:keywords}
\centering
\begin{tabular}{|l|l|}
\hline
\textbf{Urdu-C Keyword} & \textbf{Corresponding Construct} \\
\hline
\texttt{kaam}      & function definition \\
\texttt{adad}      & integer type (\texttt{int}) \\
\texttt{ashriya}   & floating-point type (\texttt{double}) \\
\texttt{agar}      & conditional (\texttt{if}) \\
\texttt{warna}     & alternative branch (\texttt{else}) \\
\texttt{jab\_tak}  & loop (\texttt{while}) \\
\texttt{wapas}     & return \\
\texttt{chaapo}    & output \\
\texttt{sach}      & Boolean true \\
\texttt{jhoot}     & Boolean false \\
\hline
\end{tabular}
\end{table}

The ten keywords were selected according to the constructs implemented in the current introductory subset, rather than on the assumption that
individual C keywords are inherently difficult to memorize. Collectively, they cover data types (\texttt{adad} and \texttt{ashriya}), conditional
branching (\texttt{agar} and \texttt{warna}), iteration (\texttt{jab\_tak}), function definition and return (\texttt{kaam} and \texttt{wapas}), output (\texttt{chaapo}), and Boolean literals (\texttt{sach} and \texttt{jhoot}). The terms were chosen to provide short and recognizable Roman Urdu labels with direct correspondences to the
supported C-like constructs. This selection provides a manageable initial vocabulary for representative introductory programs and for visualizing their transformations across the compiler pipeline. It is not claimed to be an empirically optimal or exhaustive localization of C.

Urdu-C retains conventional arithmetic, relational, logical, and assignment operators, with expression precedence following C ordering. Its syntax is defined by an LL(1)-style grammar suitable for recursive-descent parsing. A representative excerpt is shown in Listing~\ref{lst:grammar}; expression productions are omitted for brevity.


\begin{lstlisting}[style=customc,
caption={Excerpt of the Urdu-C Grammar},
label={lst:grammar}]
program    ::= func_decl*

func_decl  ::= "kaam" IDENT "(" params? ")"
               type block

type       ::= "adad" | "ashriya"

stmt       ::= var_decl | assign | if_stmt
             | while_stmt | return_stmt
             | print_stmt | expr_stmt

if_stmt    ::= "agar" "(" expr ")" block
               ("warna" block)?

while_stmt ::= "jab_tak" "(" expr ")" block

return_stmt ::= "wapas" expr? ";"

print_stmt ::= "chaapo" "(" expr ")" ";"

block      ::= "{" stmt* "}"
\end{lstlisting}

Listing~\ref{lst:fib} illustrates the language through a recursive Fibonacci program, exercising functions, integer parameters, conditional branching, recursion, arithmetic expressions, return statements, and output. Despite its localized keywords, the program structure intentionally remains close to C.

\begin{lstlisting}[style=customc,
caption={Recursive Fibonacci Program in Urdu-C},
label={lst:fib}]
kaam fib(adad n) adad {
    agar (n < 2) {
        wapas n;
    } warna {
        wapas fib(n - 1) + fib(n - 2);
    }
}

kaam main() adad {
    chaapo(fib(10));
    wapas 0;
}
\end{lstlisting}

Only reserved words are localized in the current prototype. Names such as \texttt{main} and \texttt{fib} in Listing~\ref{lst:fib} are
programmer-defined identifiers rather than English language keywords and may be replaced with other valid identifiers selected by the programmer. 
Operators, delimiters, and the overall C-like structure are intentionally retained to preserve correspondence with conventional C and to support
subsequent transfer of learning. Thus, the present localization should be understood as a transitional scaffold that reduces the English vocabulary associated with core declaration and control constructs while preserving
the notation learners will encounter later. Whether this bounded
localization produces measurable educational benefits remains an empirical
question and is not inferred from the technical results reported here.

The current implementation primarily targets Roman Urdu input, enabling localized programs to be entered without a specialized Urdu keyboard. Its Unicode-compatible source-processing infrastructure provides a basis for future support of native Urdu-script keywords and identifiers and improved Nastaliq rendering.


\section{Compiler and Visualization Framework}
\label{SEC:Comp_and_visual_frame}

The Urdu-C framework implements a modular compilation pipeline that progressively transforms source programs through lexical analysis, parsing, semantic validation, and intermediate representation generation before producing target-specific outputs. This separation allows compiler artifacts to be inspected independently while enabling multiple backends to share the same front-end.

The lexical analyzer is implemented as a hand-written Python scanner that recognizes localized keywords, identifiers, numeric literals, operators, and delimiters while ignoring whitespace and line/block comments. Invalid characters are reported with their source locations. The resulting token stream is processed by a recursive-descent parser based on the LL(1)-style grammar described in Section~\ref{SEC:urduc_lang_system}. Parsing constructs an AST, while the organization of the parsing routines preserves the precedence and associativity of C-like arithmetic, relational, and logical expressions.

Semantic analysis verifies identifier declarations, nested scopes, type compatibility, function signatures and arguments, and consistency of return expressions with declared function return types. Function signatures are registered before function bodies are analyzed, thereby supporting recursive calls. Nested scopes are maintained using a stack of symbol tables, with identifier resolution proceeding from the innermost active scope outward.

Urdu-C also incorporates typo-sensitive semantic diagnostics intended to assist novice programmers. When an undeclared identifier is encountered, the analyzer compares it with identifiers in the active scopes using Levenshtein edit distance. If a sufficiently close match exists, a ``Did you mean?'' suggestion is generated. For example, a reference to \texttt{rezult} after declaring \texttt{result} produces a diagnostic suggesting the latter. This provides more actionable feedback than simply reporting an undefined identifier.

Following semantic validation, the compiler generates TAC, which represents program behavior as a sequence of simple intermediate instructions. The implemented TAC supports assignments, arithmetic and relational operations, logical operations, labels, conditional and unconditional branches, parameter passing, function calls, returns, and output. Besides decoupling the front-end from target-specific processing, TAC has educational value because it exposes how structured source constructs are lowered into simpler operations. Its organization also provides a basis for future optimization passes.

The compiler currently provides three output paths. A textual TAC representation directly exposes the generated intermediate code. The MTM backend translates a restricted subset of Urdu-C to an eight-instruction tape-based abstract machine and includes a Python interpreter for executing the generated code. Its current implementation supports integer constants, variable copying, addition/subtraction, output, and loops over non-zero cells. The LLVM backend provides broader language support by generating textual LLVM IR for arithmetic, comparisons, control flow, and functions. The generated IR can subsequently be processed by Clang to produce native executables. Together, these backends demonstrate translation from a common front-end to both a minimal educational machine and an established low-level representation.

\begin{figure*}[t]
    \centering
    \includegraphics[width=0.98\textwidth]{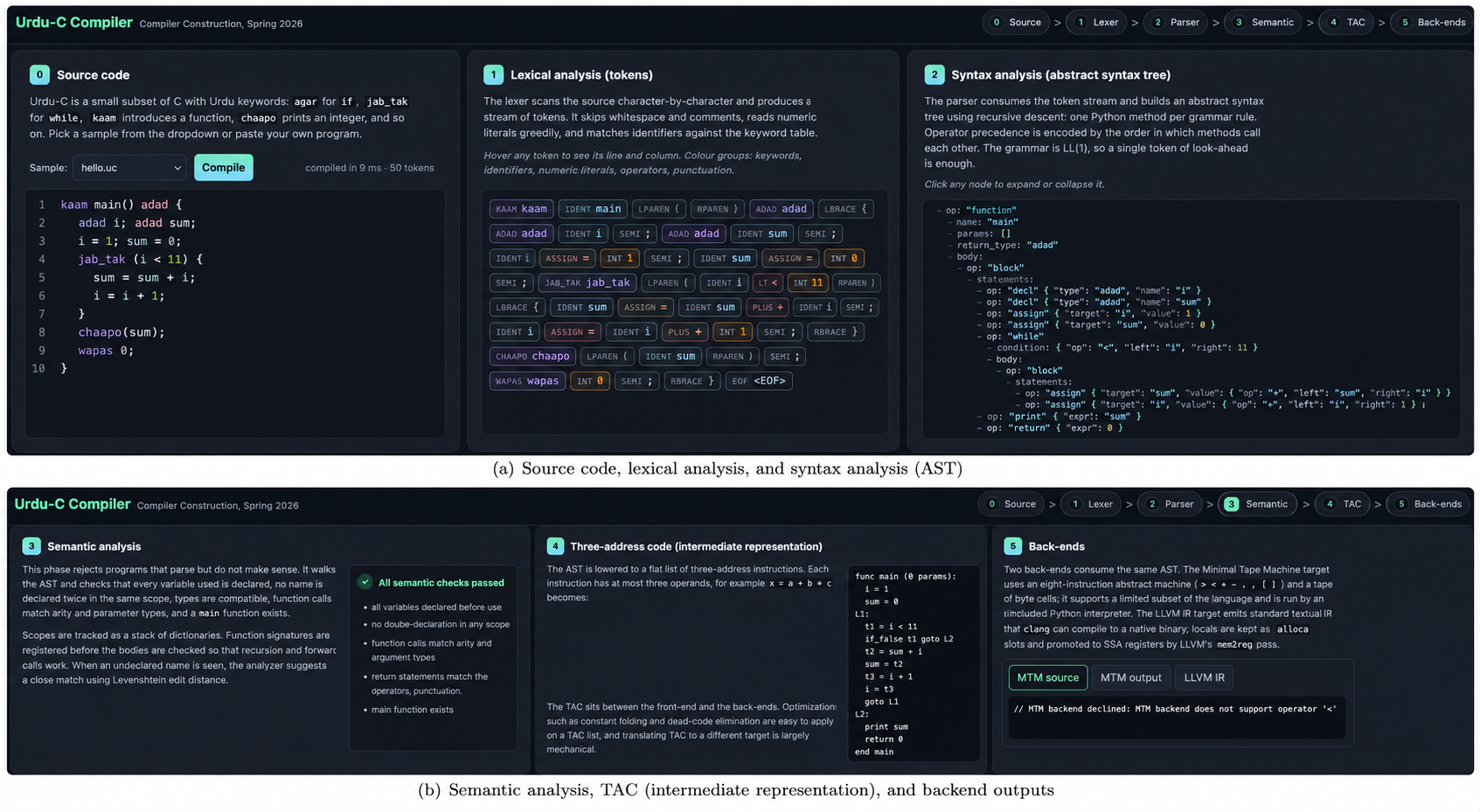}
    \caption{Urdu-C compiler-pipeline visualization interface:
(a) source program, lexical tokens, and Abstract Syntax Tree;
(b) semantic-analysis results, Three-Address Code, and backend
representations.}
    \label{fig:urduc_visualizer}
\end{figure*}

A central educational component of Urdu-C is its browser-based compiler-pipeline visualizer. A lightweight HTTP service connects the compiler with an interactive interface that exposes artifacts produced at successive compilation stages. As illustrated in Figure~\ref{fig:urduc_visualizer}, learners can inspect the source program, lexical tokens, AST, semantic-analysis results, TAC, and backend representations within a single environment. The coordinated presentation enables source-level constructs to be related directly to their lexical, syntactic, semantic, and intermediate forms, while diagnostic information identifies the stage at which an error is detected. In this way, the visualizer complements language localization by making the compilation process itself an explicit part of the learning experience.

\section{Implementation, Validation, and Discussion}
\label{SEC:implem_n_disc_n_future_direc}

Urdu-C is implemented in Python 3 as a modular compiler, with a lightweight HTTP service connecting the compiler to a browser-based interface developed using HTML, CSS, and JavaScript. The core compiler and visualization service require no third-party Python packages; Clang is needed only to translate generated LLVM IR into native executables. This lightweight implementation facilitates deployment in instructional and laboratory environments while keeping the individual compiler components sufficiently independent for experimentation and extension.

The implementation was validated using representative programs covering control flow, recursion, semantic-error detection, and the available execution backends. An iterative program computing the sum of integers from 1 to 10 generates LLVM IR that, when compiled with Clang, produces the expected result of 55. Similarly, the recursive Fibonacci program in Listing~\ref{lst:fib} successfully passes through the compiler pipeline and produces 55 for \texttt{fib(10)} using the LLVM backend. Generated MTM programs were also executed using the accompanying interpreter and produced the expected outputs. In addition, an automated suite of 13 unit and integration tests covers lexical analysis, parsing, semantic checking, TAC generation, and the MTM and LLVM backends; all tests pass for the current implementation. Diagnostic behavior was further verified using erroneous programs, including the \texttt{rezult}/\texttt{result} example discussed earlier.

An additional aspect of this validation is that the same Urdu-C front-end is exercised across substantially different target representations. TAC exposes a conventional intermediate form, MTM demonstrates translation to a deliberately minimal abstract machine, and LLVM IR provides a path toward native execution. The successful processing of representative programs through these paths provides evidence of the modularity of the compiler architecture and its ability to support heterogeneous targets. From an instructional perspective, these representations also illustrate how the same source-level constructs can be progressively lowered into forms with different levels of abstraction, connecting introductory programming concepts with topics encountered in compiler construction.

Beyond technical validation, Urdu-C is designed for two complementary
educational roles. First, its bounded Roman Urdu vocabulary is intended to
provide linguistically familiar labels for the introductory constructs
supported by the prototype while retaining the notation required for
transition to conventional C. Second, the visualization interface exposes
the transformations performed by a working compiler. The intended
educational contribution therefore arises from the combination of bounded
localization, explanatory diagnostics, and compiler-pipeline visualization,
rather than from keyword substitution alone. As illustrated in
Fig.~\ref{fig:urduc_visualizer}, the interface enables source programs to
be inspected alongside lexical tokens, ASTs, semantic-analysis results,
TAC, and backend representations rather than presenting only the final
program output. This design is intended to help compiler-construction
students connect compilation phases with artifacts produced by an
implemented compiler, while the localized constructs and explanatory
diagnostics are intended to support introductory experimentation. The
present technical validation establishes that these facilities operate as
designed; it does not establish improvements in comprehension, debugging
performance, or learning outcomes.

The current implementation intentionally supports only a subset of C. Features such as pointers, structures, dynamic memory management, file handling, and a general-purpose standard library are outside its present scope, while arrays are not yet fully supported across all backends. The MTM backend is deliberately restricted and does not implement the complete Urdu-C language. Similarly, the current visualizer primarily exposes compiler-stage artifacts rather than detailed runtime views such as memory layouts, call stacks, and dynamic execution state. Native Urdu-script keywords and identifiers and advanced Nastaliq rendering are also outside the scope of the current prototype.

Future work includes completing array support, introducing TAC-level optimizations, extending the MTM backend, and enriching the visualizer with runtime-state and memory representations. Native Urdu-script keywords and identifiers, together with improved Unicode and Nastaliq support, will further extend the localization capabilities of the environment. A controlled study with Urdu-speaking learners is also planned to compare standard C, Roman Urdu-C, and a future native-script Urdu-C environment using measures such as task-completion time, programming and debugging errors, debugging efficiency, perceived difficulty, and learner satisfaction. Such an evaluation will complement the technical validation presented in this work with empirical evidence regarding the educational effectiveness of localized programming constructs and compiler-assisted visualization.


\section{Conclusion}  \label{SEC:Conclusion}

This paper presented Urdu-C, a localized C-like compiler and educational visualization environment designed to make programming and compiler concepts more accessible to Urdu-speaking learners. The implemented language uses Roman Urdu keywords while retaining familiar procedural constructs and C-like semantics. Urdu-C provides an end-to-end educational compilation pipeline comprising lexical analysis, recursive-descent parsing, semantic checking, Three-Address Code (TAC) generation, and multiple target representations through the Minimal Tape Machine (MTM) and LLVM IR backends.

A distinguishing feature of Urdu-C is the integration of language localization with compiler-pipeline visualization. Rather than presenting compilation as a black-box process, the environment allows learners to inspect source code, lexical tokens, Abstract Syntax Trees (ASTs), semantic-analysis results, TAC, and backend representations within a unified interface. Together with typo-sensitive semantic diagnostics, this design provides learners with direct visibility into how source programs are analyzed and progressively transformed. The implementation was technically validated using representative iterative and recursive programs, backend execution, diagnostic examples, and an automated suite of 13 unit and integration tests covering the major compiler stages.

Urdu-C therefore implements a bounded localized entry point to C-like programming together with an environment for inspecting compiler-construction artifacts. Future work will extend the language and visualization capabilities, introduce compiler optimizations, and
investigate native Urdu-script constructs with improved Unicode and Nastaliq support. Most importantly, a controlled study with Urdu-speaking learners is planned to determine whether localized programming constructs
and compiler-assisted visualization affect programming comprehension, debugging performance, and learner experience compared with conventional English-based programming environments.


\bibliographystyle{IEEEtran}
\bibliography{urduc_biblio}


\end{document}